\documentclass[11pt]{article}
\usepackage[a4paper,margin=24mm]{geometry}
\usepackage{graphicx,amsmath,amssymb,booktabs,float}
\usepackage[T1]{fontenc}
\usepackage[numbers,sort&compress]{natbib}
\usepackage{xcolor}
\usepackage[hidelinks]{hyperref}
\usepackage{nicefrac}
\newcommand{\doi}[1]{\href{https://doi.org/#1}{doi:\nolinkurl{#1}}}

\title{Coherence thresholding and normalization in the identification of one-dimensional KPZ scaling}
\author{%
\begin{minipage}{\dimexpr\textwidth-2\tabcolsep\relax}
\centering\normalsize
Simon Widmann\textsuperscript{1},
Simon Betzold\textsuperscript{1},
Christian G. Mayer\textsuperscript{1},\\
Johannes Düreth\textsuperscript{1},
Siddhartha Dam\textsuperscript{1},
Sebastian Klembt\textsuperscript{2},
Sven Höfling\textsuperscript{1,*}
\\[0.7em]\small
\textsuperscript{1}Lehrstuhl für Technische Physik, Physikalisches Institut and Würzburg-Dresden Cluster of Excellence ctd.qmat, Julius-Maximilians-Universität Würzburg, Würzburg, Germany
\\[0.3em]
\textsuperscript{2}Lehrstuhl für Experimentelle Physik I, Julius-Maximilians-Universität Würzburg, Würzburg, Germany
\\[0.5em]\footnotesize
\textsuperscript{*}Corresponding author. Contact: \href{mailto:sven.hoefling@uni-wuerzburg.de}{sven.hoefling@uni-wuerzburg.de}
\\
\end{minipage}}
\date{}
\begin{document}
\maketitle
\begin{abstract}
\noindent
We examine how a combination of coherence thresholding ($|g^{(1)}_\mathrm{min}| \leq |g^{(1)}| \leq |g^{(1)}_\mathrm{max}|$) and multiplicative normalization ($|g^{(1)}_\mathrm{norm}|=\kappa |g^{(1)}|$) affects the identification of Kardar--Parisi--Zhang (KPZ) scaling in the $|g^{(1)}|$ measurements of a one-dimensional polariton condensate by~\citet{Fontaine}.
Assuming that this normalization is physically admissible, we show how selecting the stated coherence thresholds and multiplying the measured coherence by $\kappa$ produces an apparent KPZ collapse, despite a spatiotemporal Gaussian model describing the full supplied coherence map.
Joint fits of the KPZ and Gaussian models to the same coherence cuts within the stated temporal ($15\,\mathrm{ps}\leq\Delta t \leq 80\,\mathrm{ps}$) and spatial window ($30\,\mathrm{\mu m} \leq \Delta r \leq 60\,\mathrm{\mu m}$) as~\citet{Fontaine} give similar reduced $\chi^2$ using the supplied error bars.
A Gaussian model fitted to the complete supplied map has small residuals, both inside as well as outside the selected coherence threshold band.
We demonstrate how the published data support Gaussian spatiotemporal scaling over a substantially wider range than the reported KPZ regime.
Taken together, our findings show that the scaling collapse reported by \citet{Fontaine} does not provide unambiguous evidence for KPZ dynamics.
\end{abstract}

\noindent \citet{Fontaine} report KPZ scaling in the phase dynamics of a one-dimensional polariton condensate.
Their data analysis combines fitting to temporal and spatial coherence cuts with a collapse onto the one-dimensional KPZ universal scaling function.
The collapse uses narrow coherence thresholds and includes a multiplicative normalization.
Assuming such a correction is physically valid, our analysis finds that the provided coherence data support a Gaussian spatiotemporal scaling description over a broader range than the published KPZ scaling.
The restricted fits inside a coherence thresholding band $|g^{(1)}_\mathrm{min}| \leq |g^{(1)}| \leq |g^{(1)}_\mathrm{max}|$ cannot distinguish Gaussian from KPZ scaling.
The selected coherence data therefore do not uniquely support the presence of the KPZ regime. 

The multiplicative normalization used by \citet{Fontaine} is also argued to be necessary for a collapse by \citet{Bloch2026CommentKPZ2D} in their comment on two-dimensional KPZ scaling~\cite{widmann_observation_2026}.
The alternative regime proposed by \citet{Bloch2026CommentKPZ2D} concerns exponential temporal and Gaussian spatial decay.
Here, we examine the one-dimensional polariton condensate coherence data published by \citet{Fontaine}, comparing a Gaussian model in both $\Delta r$ and $\Delta t$ with KPZ scaling, asking how a combination of normalization and coherence thresholding affects the discrimination between decay laws, and thus universality classes.
We do not regard the necessity or physical justification of an additional normalization $\kappa$ as established a priori.
Allowing it nevertheless, we examine whether the data distinguish the published KPZ regime from the proposed Gaussian scaling laws.
Allowing for $\kappa$ means that the asymptotic decay fit extrapolates to $|g^{(1)}(0,0)|=1/\kappa$, rather than unity.
In fits of $-\ln|g^{(1)}|$ against $\Delta r$ or $\Delta t$, different exponents can then reproduce the same local value and slope by adjusting $\kappa$ and the nonuniversal decay amplitude.
Distinguishing the exponents $\chi$ and $\beta$ from $\kappa$ requires resolving the local curvature of the data.
Depending on measurement precision and range of the fit window, the exponents and $\kappa$ have a large covariance.

We reanalyze the published source data of~\citet{Fontaine} in Figs.~\ref{fig:cuts}--\ref{fig:map}.
Our objective is to evaluate the relative ability of KPZ scaling and Gaussian coherence decay to describe the experimental data, both within and beyond the coherence thresholds adopted by \citet{Fontaine}, and to assess whether the two models can be reliably distinguished on the basis of the available measurements.

\section{Normalization and selection}
In the following, $|g^{(1)}(\Delta r,\Delta t)|$ denotes the magnitude of the first-order coherence, where $\Delta r$ is the spatial separation and $\Delta t\geq0$ is the temporal delay.
Throughout, $\kappa$ is a multiplicative normalization, $|g^{(1)}_{\mathrm{norm}}|=\kappa |g^{(1)}|$.
The collapse coordinates are
\begin{equation}
X=|\Delta r|(\Delta t)^{-\beta/\chi},\qquad
Y=-\ln(\kappa |g^{(1)}|)(\Delta t)^{-2\beta}
=\left[-\ln|g^{(1)}|-\ln\kappa\right](\Delta t)^{-2\beta}.
\label{eq:collapse}
\end{equation}
Note that normalization changes the ordinate $Y$ of the scaling collapse by a $\Delta t$-dependent term.
In one spatial dimension, the KPZ scaling exponents are given by $\beta=1/3$ and $\chi=1/2$.
If $\kappa |g^{(1)}|\geq1$, the rescaled ordinate satisfies $Y\leq0$, so these points cannot be displayed on the logarithmic $Y$ axis.

\section{The temporal and spatial cuts}
\begin{figure}[!htbp]
\centering
\includegraphics[width=\textwidth]{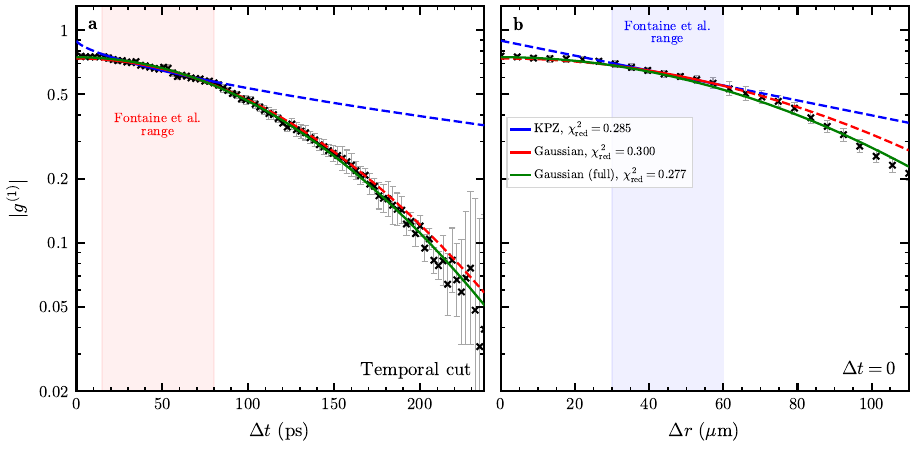}
\caption{\textbf{Joint temporal and spatial cut fits.} Source data from Ref.~\cite{Fontaine}: temporal coherence in \textbf{a} and spatial coherence in \textbf{b}.
The blue and red curves are KPZ and Gaussian fits to the respective restricted windows.
Green curves are Gaussian fits to all displayed data.
The shaded regions indicate the restricted windows used by \citet{Fontaine}.
Dashed lines show the extrapolations of the fitted functions beyond their fitted ranges.
The legend shows reduced $\chi^2$ values for the joint fits.
}
\label{fig:cuts}
\end{figure}

Figure~\ref{fig:cuts}\textbf{a} and \textbf{b} compare the supplied temporal cut and spatial cut at $\Delta t=0$, respectively, with KPZ and Gaussian decay.

\noindent We use the supplied cut values for the asymptote fits.
For the KPZ scaling, we fit the asymptotes 
\begin{align}
-2\ln |g^{(1)}(0,\Delta t)|&=2\ln\kappa_{\mathrm{KPZ}}+c_t (\Delta t)^{2\beta}
=2\ln\kappa_{\mathrm{KPZ}}+c_t (\Delta t)^{2/3},\\
-2\ln |g^{(1)}(\Delta r,0)|&=2\ln\kappa_{\mathrm{KPZ}}+c_r|\Delta r|^{2\chi}
=2\ln\kappa_{\mathrm{KPZ}}+c_r|\Delta r|.
\end{align}
The spatiotemporal Gaussian scaling is given by
\begin{equation}
-2\ln |g^{(1)}_{\mathrm G}(\Delta r,\Delta t)|
=2\ln\kappa_{\mathrm G}+a_t(\Delta t)^2+a_r|\Delta r|^2,
\label{eq:gaussian}
\end{equation}
corresponding to $\beta=1$ and $\chi=1$.
Both the KPZ and Gaussian asymptote fits minimize the reduced $\chi^2$ in $\ln|g^{(1)}|$, using the error bars supplied by \citet{Fontaine}.
The supplied temporal delays are uniformly spaced.
The spatial separations are sampled at the spacing of the one-dimensional lattice, and are therefore equally spaced.
Consequently, each cut samples equal intervals of its respective coordinate, and the full map samples equal areas in the $(\Delta r,\Delta t)$ plane.
Each joint cut fit has three parameters: two positive coefficients $c_t$, $c_r$ or $a_t$, $a_r$ and one normalization shared between its temporal and spatial cuts.
The KPZ and Gaussian fits to the windows reported by \citet{Fontaine} are shown in Fig.~\ref{fig:cuts}\textbf{a},\textbf{b} in blue and red.

Both models use the stated windows, $15\,\mathrm{ps}\leq \Delta t\leq80\,\mathrm{ps}$ and $30\,\mathrm{\mu m}\leq \Delta r\leq60\,\mathrm{\mu m}$~\cite{Fontaine}, shaded in Fig.~\ref{fig:cuts}\textbf{a},\textbf{b}.
These ranges result in 25 data points along the temporal and 7 along the spatial asymptote.
The blue KPZ and red Gaussian curves are displayed as solid lines within these windows.
Their extrapolations (dashed) show how both predictions continue outside the fitted range.
For each model, the temporal and spatial asymptotes are fitted jointly, with one shared normalization and separate temporal and spatial coefficients.
The joint fits give reduced chi-squared values of $\chi^2_{\mathrm{red,KPZ}}=0.2847$ for KPZ and $\chi^2_{\mathrm{red,G}}=0.3003$ for Gaussian decay, with 29 degrees of freedom in both cases. 
Within these narrow fitting windows, the residuals therefore do not distinguish KPZ from Gaussian scaling.
The fitted normalizations are $\kappa_{\mathrm{KPZ}}=1.118\pm0.022$ and $\kappa_\mathrm{G}=1.354\pm0.012$, where the uncertainties denote one standard error from the fit.

The green curves in Fig.~\ref{fig:cuts}\textbf{a},\textbf{b} show a separate, error-weighted Gaussian fit to the full supplied asymptote cuts.
This fit follows the decay over a broader range than the restricted KPZ fit.
Including all supplied points gives $\chi^2_{\mathrm{red,G,full}}=0.2774$ with 112 degrees of freedom and $\kappa_{\mathrm{G,full}}=1.3361\pm0.0062$.
Although the $\chi^2_{\mathrm{red,G,full}}$ is smaller than those of the restricted fits, the different data range prevents this value from being a direct indicator of better fit quality.

\citet{Fontaine} already report a departure from KPZ scaling for $\Delta t\geq80\,\mathrm{ps}$, attributed to slow reservoir fluctuations.
Their Supplementary Information (Sec.~IV\,B\,4 and Fig.~S15) links the faster decay at long timescales to inhomogeneous spectral broadening~\cite{Fontaine}.

\section{Effects of coherence thresholding and normalization on the scaling collapse}
\begin{figure}[!t]
\centering
\includegraphics[width=.95\textwidth]{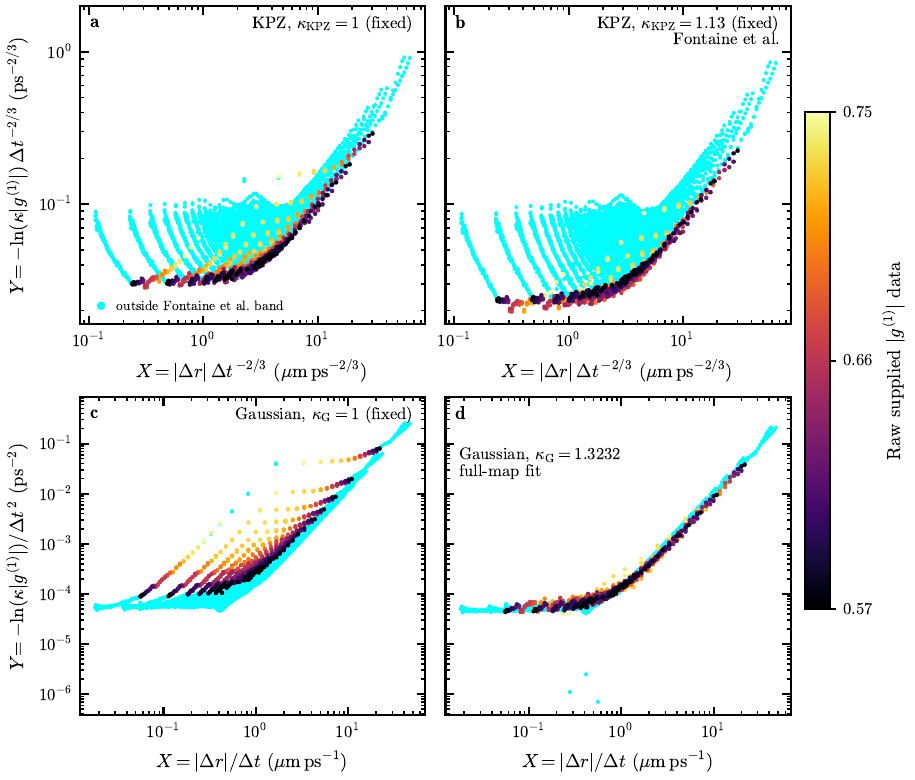}
\caption{\textbf{Coherence thresholding and normalization in KPZ and Gaussian scaling collapse coordinates.}
KPZ coordinates are shown in \textbf{a},\textbf{b} and Gaussian coordinates in \textbf{c},\textbf{d}, following Eq.~\eqref{eq:collapse}.
The left panels use $\kappa=1$, whereas the right panels use the published KPZ normalization determined by \citet{Fontaine} in \textbf{b}, or the full-map Gaussian normalization in \textbf{d}, $\kappa_{\mathrm G}\simeq1.32317$, shared with Fig.~\ref{fig:map}\textbf{b}.
The color bar data points indicate raw coherence within $0.57\leq|g^{(1)}|\leq0.75$.
Cyan data points lie outside this band.
}
\label{fig:collapse}
\end{figure}

Figure~\ref{fig:collapse}\textbf{a} and \textbf{b} display the full supplied 2D $|g^{(1)}|$ map in KPZ scaling collapse coordinates: panel \textbf{a} uses $\kappa=1$, while panel \textbf{b} uses the published $\kappa_{\mathrm{KPZ}}=1.13$~\cite{Fontaine}.
The color scale shows points within the coherence band $0.57\leq|g^{(1)}|\leq0.75$.
Cyan markers show the points outside of the band.
Both spatial directions $0<\Delta r$ and $\Delta r<0$ are kept without averaging.

For Gaussian decay, we use the collapse coordinates of Eq.~\eqref{eq:collapse} with $\beta=\chi=1$.
Panels \textbf{c} and \textbf{d} show the respective raw and normalized scaling collapses in Gaussian coordinates, before and after applying $\kappa_{\mathrm G}\simeq1.32317$ determined from the Gaussian fit to the full 2D coherence map described below.
A similar scaling collapse is achieved when using $\kappa_\mathrm{G}=1.354\pm0.012$ determined from the asymptote fits in Fig.~\ref{fig:cuts}.
No uncertainty is given for the full-map value because the full 2D map is not supplied with error bars.

In Fig.~\ref{fig:collapse}\textbf{b}, the selected KPZ data points mostly form a narrow curve, while the cyan points outside the coherence band have a broader distribution.
Comparing panels \textbf{a} and \textbf{b} shows how normalization changes the scaling collapse.
The scaling collapse in Gaussian coordinates also depends strongly on the normalization (panels \textbf{c} and \textbf{d}), with a broad range of points outside the thresholding range following the Gaussian scaling collapse in \textbf{d}.
In Fig.~\ref{fig:collapse}, we only compare the scaling collapses visually, without fitting a scaling function or quantifying the collapse quality.
The source data provide no uncertainties for the full 2D $|g^{(1)}|$ map, so we do not perform error-weighted hypothesis tests on the scaling collapses.
We do however note that Fig.~\ref{fig:collapse}\textbf{d} visually shows the most convincing scaling collapse, indicating Gaussian scaling beyond the coherence thresholding band investigated by \citet{Fontaine}.

The logarithmic axes of the scaling collapses require $\Delta t>0$, $|\Delta r|>0$ and $0<\kappa|g^{(1)}|<1$.
Points that do not fulfill these requirements are not shown in Fig.~\ref{fig:collapse}.

\section{Full-map residuals}
\begin{figure}[!t]
\centering
\includegraphics[width=\textwidth]{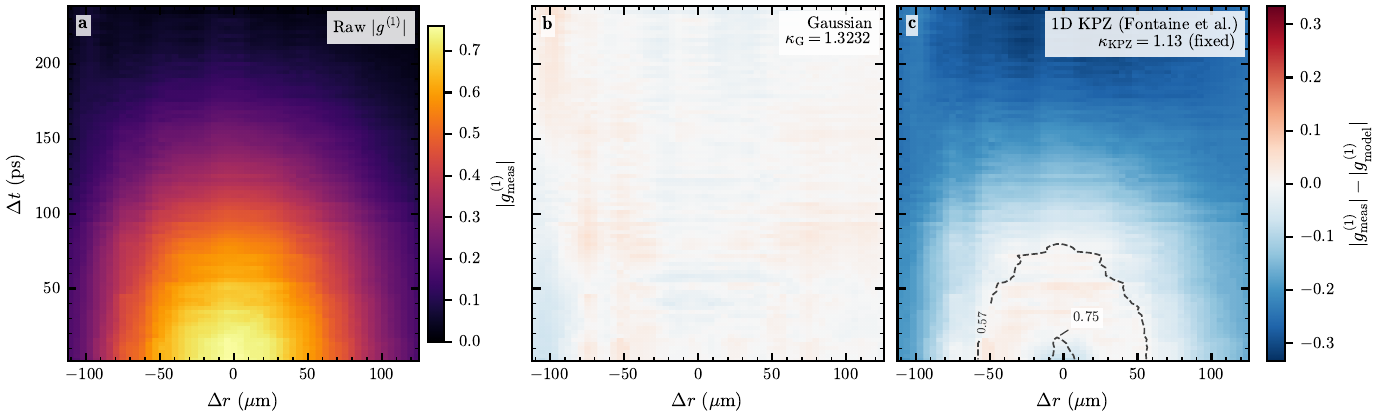}
\caption{\textbf{2D coherence map and model residuals.} Panel \textbf{a} shows the supplied coherence map.
Panels \textbf{b},\textbf{c} show $|g^{(1)}_{\mathrm{meas}}|-|g^{(1)}_{\mathrm{model}}|$ for the full-map Gaussian fit and the published KPZ fit, respectively.
Both panels share the same color map scale.
The contour lines in \textbf{c} mark the thresholds of the measured raw coherence between $0.57$ and $0.75$.
}
\label{fig:map}
\end{figure}

We next ask how far each description agrees with the measured coherence data, beyond the band selected by thresholding.
We compare the full-map Gaussian fit with the published KPZ scaling, solved for $|g^{(1)}|$, extended over the same measured points.
Both give small residuals within the band, while the Gaussian agrees over a broader range.
Figure~\ref{fig:map}\textbf{a} shows the supplied 2D $|g^{(1)}(\Delta r,\Delta t)|$ map.

Due to the absence of error bars in the supplied 2D coherence map, we report unweighted residuals.
We therefore do not determine a reduced $\chi^2$, nor do we perform proper statistical analyses, such as hypothesis tests.
In the 2D coherence map, we fit $|g^{(1)}(\Delta r, \Delta t)|$ with Eq.~\eqref{eq:gaussian} solved for $|g^{(1)}|$ to all entries where $\Delta t>0$ using unweighted least squares.
This yields
\begin{equation}
a_t=9.39511\times10^{-5}\,\mathrm{ps}^{-2},\quad
a_r=1.87235\times10^{-4}\,\mathrm{\mu m}^{-2},\quad
\kappa_{\mathrm G}=1.32317.
\end{equation}

Fitting $\ln|g^{(1)}|$ gives similar results, but potentially overweights values with small coherence, where the relative errors are likely larger, as suggested by the error bars of the asymptote cuts in Fig.~\ref{fig:cuts}\textbf{a},\textbf{b}.

For the KPZ residual in Fig.~\ref{fig:map}\textbf{c}, we do not fit anything, but reconstruct the coherence map directly from the scaling function $F$ tabulated in the supplied source data~\cite{Fontaine}, which already includes the nonuniversal parameters that shift the scaling function in the log-log plot to fit the KPZ scaling function inside of the stated coherence threshold band.
At each measured point with $\Delta t>0$, we linearly interpolate the supplied $F(u)$ at $u=|\Delta r|/(\Delta t)^{2/3}$.
The expected coherence is then given by
\begin{equation}
|g^{(1)}_{\mathrm{KPZ}}(\Delta r,\Delta t)|
=\kappa_{\mathrm{KPZ}}^{-1}\exp\!\left[-\frac{(\Delta t)^{2/3}}{2}F\!\left(\frac{|\Delta r|}{(\Delta t)^{2/3}}\right)\right],
\label{eq:kpz_map}
\end{equation}
with the published normalization $\kappa_{\mathrm{KPZ}}=1.13$.
The tabulated coordinate range of $u$ covers all measured points at positive delay, so no extrapolation of the table is required.
Refitting the full map with free nonuniversal parameters that translate the scaling function in the log-log scale yields $\kappa_{\mathrm{KPZ}}<1$, which is not compatible with interpreting the normalization as a correction for incoherent-background dilution.

Figure~\ref{fig:map}\textbf{b} and \textbf{c} show the difference of the measured and predicted coherence for the Gaussian fit and the published KPZ scaling, extended to the full 2D map, on the same color scale.
The Gaussian residuals remain small across the full map, so that panel \textbf{b} appears nearly white, the color of zero residual.
In contrast, the larger residuals of the KPZ model indicate a systematic deviation between the model and the measured coherence.
The two contour lines in panel \textbf{c} indicate the threshold region of the measured coherence between $0.57$ and $0.75$.
Table~\ref{tab:map_residuals} lists the unweighted root-mean-square residuals over the full $|g^{(1)}(\Delta r, \Delta t)|$ map, within the coherence band, and outside it.

More precisely, the root-mean-square error (RMSE) for model $M$ and evaluation region $S$ is given by
\begin{equation}
\mathrm{RMSE}_{M,S}
=\sqrt{\frac{1}{N_S}\sum_{i\in S}
\left(|g^{(1)}_i|-|g^{(1)}_{M,i}|\right)^2}.
\label{eq:map_rmse}
\end{equation}
Here, ``error'' refers to the residual between a measured coherence value, and its value predicted by the model.
$N_S$ is the number of data points in $S$, and the model $M$ is either Gaussian or KPZ.
Both models are evaluated on the same points.

\begin{table}[H]
\centering
\caption{\textbf{Root-mean-square errors of the KPZ and Gaussian models.} The values are calculated using Eq.~\eqref{eq:map_rmse}.
All points use $\Delta t>0$.
The thresholding band in $|g^{(1)}|$ is defined for the measured, unnormalized coherence.
Numerical inputs and evaluation rules are specified in the Appendix.}
\label{tab:map_residuals}
\vspace{6pt}
\begin{tabular}{lrrr}
\toprule
Region $S$ & $N_S$ & $\mathrm{RMSE}_{\mathrm{Gaussian},S}$ & $\mathrm{RMSE}_{\mathrm{KPZ},S}$ \\
\midrule
Full map & 4,806 & 0.01475 & 0.19184 \\
Band: $0.57\leq|g^{(1)}|\leq0.75$ & 564 & 0.01335 & 0.01549 \\
Outside band & 4,242 & 0.01492 & 0.20412 \\
\bottomrule
\end{tabular}
\end{table}

Both models give similar, small residuals within the selected coherence band, while the Gaussian also describes the broader map.
Note that the RMSE for the Gaussian scaling model in the thresholded band is calculated from the fit parameters, determined for the full-map fit.
Despite that, the Gaussian RMSE remains small for any choice of the coherence thresholds, while the RMSE of the published KPZ fit is small only within a narrow coherence band.
Fitting the Gaussian model only within the thresholded region would yield an even smaller RMSE and thus, a better fit.

\section{Implications}
Assuming that a data normalization $|g^{(1)}_\mathrm{norm}|=\kappa |g^{(1)}|$ is physically justified, we show that Gaussian spatiotemporal scaling describes the coherence data supplied by \citet{Fontaine} over a broader range than the published KPZ description.
Within the reported fitting windows, both models give similar uncertainty-weighted residuals.
Therefore, the scaling regime inside the region published by \citet{Fontaine} cannot be uniquely attributed to the 1D KPZ universality class.
We find that Gaussian spatiotemporal decay describes the full measured coherence map, while its normalized collapse extends beyond the selected coherence band (Figs.~\ref{fig:cuts}\textbf{a},\textbf{b} and \ref{fig:collapse}\textbf{d}).
We quantify these findings by analyzing the full-map residuals (Fig.~\ref{fig:map}\textbf{b},\textbf{c}).
Even within the coherence band that is stated by the authors to belong to the 1D KPZ universality class, the full-map Gaussian fit gives residuals similar to those of the published KPZ fit.
Without uncertainties for the full coherence map, fit residuals quantify agreement with the measured values but do not provide a proper hypothesis test.

\appendix
\section{Numerical definitions and reproducibility}
The MD5 checksums of the XLSX files downloaded from Nature on 5 November 2026 are listed below. The checksums refer to the complete files including metadata, as provided online.
\begin{center}
\begin{tabular}{ll}
File & MD5 checksum \\
\path{41586_2022_5001_MOESM3_ESM.xlsx} & \texttt{4ddd63b1f6ceedb4321bb911693d8a37} \\
\path{41586_2022_5001_MOESM4_ESM.xlsx} & \texttt{a01b3cad7cde92e013d55f4b2090d62a} \\
\path{41586_2022_5001_MOESM5_ESM.xlsx} & \texttt{bea8e4b865c07053040b4406dca5f399}
\end{tabular}
\end{center}
The supplied data for Ref.~\cite{Fontaine} are listed in the table above.
We derive the cut uncertainties from half the difference between the error bar bands in $-2\ln|g^{(1)}|$.
On the supplied data, the stated fit windows select 25 temporal and 7 spatial data points.
With three fitted parameters, each restricted joint fit has 29 degrees of freedom.
The full-cut Gaussian fit uses all 89 temporal and 26 spatial data points, giving 112 degrees of freedom.
The supplied KPZ scaling curve is tabulated in the XLSX files.
These values are the inputs to the reconstruction in Eq.~\eqref{eq:kpz_map}.
The band in the 2D coherence map obtained by thresholding contains 564 entries.
The logarithmic collapse plots additionally exclude the column labeled $\Delta r=0$.
Our KPZ collapse and map-residual comparison use the published normalization $\kappa_{\mathrm{KPZ}}=1.13$ and the theoretical exponent $2/3$.
The cut-fit standard errors assume zero covariance between different data points.

\paragraph*{Use of generative AI}
During the preparation of this manuscript, the authors used large language models (Claude, Anthropic, and Codex, OpenAI) for language editing, for drafting individual passages and for cross-checks of the analysis.
The authors reviewed and verified all content and take full responsibility for it.

\bibliographystyle{unsrtnat}
\bibliography{references}
\end{document}